\documentclass[11pt]{article}
\usepackage[preprint]{acl}

\usepackage{times}
\usepackage{latexsym}
\usepackage[T1]{fontenc}
\usepackage[utf8]{inputenc}
\usepackage{microtype}

\usepackage{graphicx}
\usepackage{booktabs}
\usepackage{flafter}
\usepackage{amsmath}
\usepackage{listings}

\title{Protocol and Agreement State for Multi-Agent LLM Conflict Resolution}

\author{Wissam Merhi and Aki Härmä  \\
  Department of Advanced Computing Sciences \\
  Maastricht University \\
  \texttt{wissammerhi6@hotmail.com} \\
  \texttt{aki.harma@maastrichtuniversity.nl}}

\begin{document}
\maketitle

\begin{abstract}
Negotiations between language agents can lead to prolonged disagreement loops that waste tokens, energy, and carbon, while already agreed-to issues may get lost due to the limited context window. This paper proposes two complementary solutions: a conflict resolution protocol that agents must follow when they disagree, and a shared agreement state that tracks open and resolved issues; when no open issues remain, the debate is resolved. We evaluate them on eleven product planning scenarios where three GPT-5.4-nano agents must reach consensus under budget and timeline constraints. The protocol alone proves insufficient for convergence, while the full system resolves 104/104 negotiations that entered disagreement, reducing token usage by roughly 77\% relative to the baseline along with estimated cost, carbon emissions, and completion time while achieving the highest plan quality in a blinded LLM-as-judge evaluation.
\end{abstract}

\section{Introduction}
\label{sec:introduction}

LLMs are increasingly used as components of complex agentic workflows rather than as single-response systems.

These workflows can have multiple LLM-based agents taking on different roles, criticising each other, and collaborating to arrive at a final decision. This is useful because many real-world tasks require more than one point of view: a product decision might need input from a product manager, a software engineer, and a business stakeholder, each identifying different risks, constraints, or opportunities.

But multi-agent LLM systems also introduce new challenges. When several agents interact, the discussion can be long, repetitive, and inefficient. Agents can get trapped in loops over the same issue, reach poor compromises too early, or fail to grasp what is truly causing the disagreement, increasing token usage, monetary cost, latency, and estimated energy and carbon consumption. Prior work has shown that models can improve their answers through debate and critique with other models \citep{du2024improving}, but more rounds mean more model calls, tokens, cost, and environmental footprint: unrestricted discussion may be too expensive for practical deployment. Parallel problems have been addressed, for example, in intersection management of autonomous vehicles, see \citep{dresner2008agent}, and multi-agent social simulation \citep{noda_multi-agent_2010,hu_multi-agent_2026} in general. However, it seems that there has been little attention to this in recent works on language agents.  

This paper investigates whether a conflict resolution protocol, combined with an explicit shared agreement state, can improve the efficiency of multi-agent LLM discussions without sacrificing the quality of the final answer. Agents enter the protocol when they disagree. Rather than allowing an open-ended debate, the protocol requires the disagreement to follow two structured behaviours, \textbf{Critique} and \textbf{Reflect}. The agreement state complements this by persisting the outcome of each Critique-Reflect exchange as a structured ledger of open and resolved issues, so that what has already been settled remains accessible no matter how long the negotiation continues. Neither element operates alone: the protocol makes disagreement more explicit and more productive, and the agreement state allows that productivity to be measured and acted on by the orchestration layer rather than re-discovered from raw dialogue at every turn.

The core research problem is twofold. Without constraints, agents may reiterate arguments already made, disregard criticisms, or reach consensus without properly resolving the conflict; and even when a protocol governs how agents disagree, the resolution is not guaranteed to hold, because negotiation history stored as raw conversation text allows settled disputes to be reopened as the context grows. This paper addresses how a conflict resolution protocol with an explicit shared agreement state can be designed to reduce the computational cost, token usage, environmental footprint, and number of discussion rounds in multi-agent LLM workflows. 
\begin{figure}[t]
    \centering
    \includegraphics[width=0.72\columnwidth]{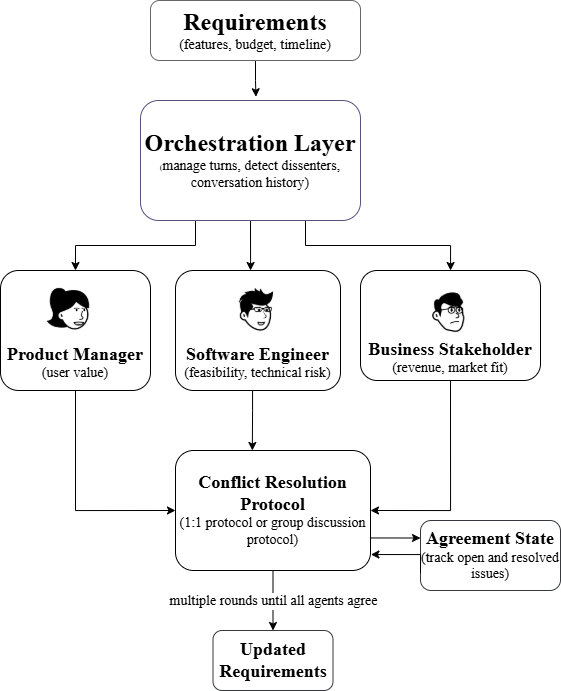}
    \caption{Proposed protocol and state architecture to resolve conflicts between AI agents.}
    \label{fig:architecture}
\end{figure}

 In this paper, we focus on an AI-assisted product planning use case, where the requirements of a software product are jointly defined by agents representing different stakeholders. In real-world product development, stakeholders frequently differ over what should be included in a system \citep{nahar2022collaboration}. This use case was selected because it inherently generates conflict, so the protocol is tested where disagreement is anticipated rather than where agents are likely to agree right away. The evaluation is a three-way ablation between an unstructured baseline, the protocol alone, and the protocol combined with the shared agreement state, over eleven scenarios spanning three difficulty tiers (Section~\ref{sec:scenarios}). It considers both efficiency (turns, token usage, estimated monetary cost, and estimated carbon emissions) and quality, since there is little use in achieving consensus quickly if the consensus reached is wrong or not useful.

The main contribution is a protocol-based approach to structure disagreement in multi-agent LLM workflows, together with a shared agreement state (Figure~\ref{fig:architecture}) that persists resolved issues within the negotiation and prevents them from being revisited as the context expands. The paper does not argue that fewer rounds are always better; it asks whether structured conflict resolution can reduce unnecessary debate while permitting enough interaction for agents to discover problems, modify proposals, and reach a valid final decision.

\section{Related Work}
\label{sec:relatedwork}

\paragraph{Classical multi-agent systems.}
Classical MAS research established autonomy, roles, protocols, beliefs, negotiation, and convergence as core vocabulary \citep{wooldridge1995intelligent, shoham1993agent, wooldridge2009introduction}. The Belief-Desire-Intention model \citep{rao1995bdi} provides an explicit, updatable internal state, which our shared agreement state parallels for the negotiation itself; industrial case studies show that coordination and conflict resolution are among the most prevalent issues in deployed multi-agent systems \citep{jennings1995applying}; and organisational models and classical protocol work formalise role-based design with predetermined interaction protocols \citep{ferber2003agents, zambonelli2003developing, smithContractNetProtocol1980}. The main drawback of this literature for the current setting is its assumption of a predetermined, finite action space; LLM-based agents produce natural language at inference time, so classical convergence proofs do not apply directly. The proposed design adapts the classical principles of role separation, protocol-governed interaction, and structured state to this stochastic setting.

\paragraph{Prompting and structured reasoning.}
Explicit structuring of the reasoning process consistently produces more reliable outputs than unconstrained generation \citep{wei2022chain, wang2022self, yao2023tree, yao2022react}. Iterative self-improvement methods such as Self-Refine \citep{madaanSelfrefineIterativeRefinement2023} and Reflexion \citep{shinnReflexionLanguageAgents2023} are the closest analogues to our Reflect behaviour and agreement state; Reflexion in particular maintains a persistent memory of past feedback injected into future contexts. The key difference is that our critique and revision steps are distributed among agents with genuinely conflicting role-based priorities, so the conflict resolved is a real disagreement rather than a quality gap in a single agent's output.

\paragraph{LLM-based multi-agent collaboration.}
Frameworks such as CAMEL \citep{li2023camel}, MetaGPT \citep{hong2023metagpt}, AutoGen \citep{wu2024autogen}, ChatDev \citep{qian2024chatdev}, and AgentVerse \citep{chen2023agentverse} operationalise structured roles, communication patterns, and memory management, and multi-agent debate improves factuality and reasoning at the cost of additional rounds \citep{du2024improving, chen2024reconcile, liang2024encouraging}. However, structured debate is often expensive and inconsistent without explicit control \citep{smit2024should}, agent agreeableness strongly shapes consensus dynamics \citep{chen2023multi}, and sycophancy can produce premature, low-quality consensus, which CONSENSAGENT addresses through prompt optimisation \citep{pitre2025consensagent}. A graph-theoretic account identifies logical frustration in imbalanced critique cycles as a structural cause of non-convergence \citep{javed2026graph}, and recent field studies confirm that coordination failures are a common production problem shaped by architectural choices \citep{liu2026largescale, orogat2026understanding, khan2026beyond}. A limitation shared by these frameworks is the lack of a formal conflict-resolution mechanism that guarantees convergence: negotiation history is represented as plain text, and previously resolved conflicts can be reopened as the context expands. Closest to our approach, \citet{barbi2025preventing} move control out of the agents entirely, monitoring agent uncertainty during action selection and rolling back the communication channel when a failure is predicted; their qualitative analysis reports agent collapse, in which an agent repeatedly requests information it has already received, and recall failure of information shared earlier, as recurring trigger categories. \citet{pandian2025snap} likewise treat persistent non-convergence between agents as a detectable signal and intervene once it is observed. Both detect a problem and then act on it from outside the agent, as in the proposed system, but their interventions add turns rather than removing them, and their triggers are statistical rather than a deterministic condition on a recorded state. The proposed design has an explicit shared agreement state and an enforcement invariant defined over it.

\paragraph{Memory and context management.}
The lost-in-the-middle result of \citet{liuLostMiddleHow2024} shows that models recover information placed in the middle of long contexts unreliably, which is precisely where early resolutions end up in a long transcript. Externalised, structured memory designs such as MemGPT \citep{packerMemGPTLLMsOperating2023}, MemoryBank \citep{zhongMemorybankEnhancingLarge2024}, and the skill library of Voyager \citep{wangVoyagerOpenendedEmbodied2023} support the same insight underlying our agreement state: knowledge is more dependable when stored in a compact, explicitly retrievable form than when reconstructed from a long unstructured context. In a single-agent setting, \citet{rozanov2025stateact} report that tracking an explicit state across turns reduces the average number of steps needed to complete a task by roughly a third relative to an unstructured baseline, which mirrors the turn reductions we observe. Externalised memory is not beneficial by default, however: \citet{lindenbauer2025knowledge} found that injecting distilled memory degrades task success, and trace the loss to individual irrelevant items biasing the agent toward the wrong part of the search space. Their memory is accumulated across separate task instances and supplied wholesale, whereas the proposed agreement state is scoped to a single negotiation, contains only issues the participating agents have raised, and is updated through explicit markers rather than distillation.

\paragraph{Evaluation and environmental cost.}
In this work, an LLM-as-a-judge evaluation with a binary rubric was adopted to mitigate the verbosity bias documented by \citet{zhengJudgingLlmasajudgeMtbench2023} and \citet{duboisLengthcontrolledAlpacaevalSimple2024}. Environmental accounting follows the bottom-up, per-query inference-energy methodology of \citet{oviedo2025energy}, in line with the broader literature on the energy and carbon footprint of LLM inference \citep{jegham2025hungry, luccioni2024power, samsi2023words}.

\section{Method}
\label{sec:method}

An \textit{agent} is an LLM instance assigned a specific stakeholder role through its system prompt. \textit{Consensus} is reached when all participating agents accept the current proposal; it does not require that every agent gets what it wants, only that no agent has a compelling remaining objection. \textit{Disagreement} arises when one or more agents reject the current proposal, and is treated as a relation between two agents or between an agent and a specific proposition. A \textit{turn} is one agent generating one response; a \textit{round} is a larger interaction unit in which agents collectively evaluate or alter the proposal.

\subsection{Agent Design and Role Specialisation}
\label{sec:agent-design}

Each agent is assigned a distinct stakeholder role through its system prompt: a \textbf{Product Manager} focused on user value, feature completeness, and product coherence; a \textbf{Software Engineer} focused on delivery feasibility, technical risk, and scope realism; and a \textbf{Business Representative} focused on commercial impact, enterprise readiness, and revenue potential. This role separation is deliberate: multi-agent systems tend to produce more accurate outcomes when agents hold genuinely different perspectives \citep{du2024improving}, and it makes disagreement structurally expected rather than incidental. Each agent also receives an explicit consensus rule that specifies when it should accept or reject the current plan. The complete role prompts and protocol templates are provided in Appendix~\ref{app:prompts}.

\subsection{The Conflict Resolution Protocol}
\label{sec:protocol-design}

The conflict resolution protocol is a set of instructions and behaviours that agents must follow when a conflict occurs. Rather than letting agents argue back and forth freely, it specifies what kind of response an agent must give when it disagrees and how the discussion should proceed toward resolution. The protocol is realised entirely through prompting and enforces two structured behaviours:

\begin{itemize}
    \item \textbf{Critique:} The dissenting agent states why it does not accept the current proposal. The critique must be specific and tied to the constraints of the task, such as budget, timeline, feasibility, missing requirements, or contradictions. Vague objections or restatements of the same stance are not valid critiques.
    \item \textbf{Reflect:} The agent that receives the critique must engage with the objection rather than ignore it or repeat its previous answer. In reflection, the agent compares the critique against its current proposal and decides whether the objection is valid, partially valid, or not valid, giving a clear justification.
\end{itemize}

The protocol does not require agents to agree immediately; it makes disagreement more productive by demanding actionable critiques and concrete responses to them (illustrated abstractly in Figure~\ref{fig:critique-reflect-cycle}, Appendix~\ref{app:diagrams}).

\subsection{Negotiation Phases and Protocol Activation}
\label{sec:protocol-impl}

Every run follows a fixed sequence of phases. First, the Product Manager produces an initial prioritisation plan. Second, the Software Engineer and Business Representative independently review this plan and declare their initial positions; keeping this review independent avoids anchoring effects. The system then selects a discussion mode based on the number of dissenters. If both reviewers consent immediately, no further discussion is required. If one agent dissents and the protocol is inactive, the dissenting agent enters an open-ended one-on-one loop. If one agent dissents and the protocol is active, it enters the structured 1:1 procedure. If both agents dissent and the protocol is active, the system enters a group resolution procedure that handles multiple simultaneous conflicts through pairwise exchanges. The protocol therefore only activates when needed, adding no overhead in runs where agents reach immediate agreement.

\paragraph{1:1 protocol.}
The Critique/Reflect cycle underlying one-to-one conflict resolution is shown in Appendix Figure~\ref{fig:one-on-one-protocol}. On its first pass, the critic must surface every objection it holds under the shared agreement state in a single issue-discovery turn, rather than introducing them one at a time across rounds; this pass closes immediately afterward, so subsequent critique turns are restricted to verifying previously raised issue IDs and any genuine regressions introduced by the latest revision, never new criteria. The proposer then reflects on the current set of open issues, revises the plan, and reports which issue IDs the revision addresses. Both agents read the same agreement state and conversation history before every turn, and the exchange repeats until no open issues remain for the pair or the run exhausts its turn budget. The agents do not negotiate the protocol between themselves: the orchestration layer assigns the critique role to the dissenter and the reflect role to the proposer, and injects the protocol instructions, agreement state, and history into every turn.

\paragraph{Group protocol.}
When both reviewers dissent, the group discussion protocol is activated (Appendix Figure~\ref{fig:group-discussion-protocol}). Each round proceeds through three phases: agents first declare which of their peers they disagree with and why; every resulting pair then resolves its conflict by invoking the same 1:1 protocol, while the remaining dissenters re-evaluate the updated plan against their own open issues; finally, all agents ratify the plan in a single pass. Because the agreement state is shared across every pairing within a round, an issue resolved in one pairing is immediately visible in the next, and an agent that previously consented can be reinstated as a dissenter if a later revision reopens one of its issues. The round repeats until no dissenters remain or the round limit is reached.

\subsection{Shared Agreement State}
\label{sec:agreement-state}

The shared agreement state persists across all turns and pairings within a run. It maintains a list of open issues, each identified by a unique label, and a list of resolved issues, each accompanied by a short description of how it was closed. The state is updated after every agent turn: when a dissenting agent raises an objection, it is added to the open list; when the proposer addresses it and the dissenting agent confirms the resolution, it is moved to the resolved list. This movement is determined by explicit markers in the agent's output, not by inference from free text.

The state is shared across all conflict pairs, so a resolution reached between the Product Manager and the Software Engineer is visible to the Business Representative before it evaluates the plan, preventing the same issue from being relitigated in a later pairing. This directly addresses the context-window limitation identified in the related work \citep{liuLostMiddleHow2024}: prior multi-agent systems store negotiation history as raw conversation text, which may be truncated or lost as the context grows. By maintaining a compact structured representation of what has been agreed and what remains open, injected verbatim into every subsequent prompt, the system ensures that prior resolutions remain accessible regardless of conversation length. The open-issue list is also the structure over which the convergence guarantee is defined.

\subsection{Structured Output and Response Parsing}
\label{sec:output-parsing}

The orchestration layer must be able to read each agent's decision deterministically; free-text responses would require a second model call to interpret intent, adding cost and error. Agents therefore produce responses in a fixed template with three fields: a binary consensus decision (\texttt{YES} or \texttt{NO}), a revised version of the full plan if changes are proposed, and a brief explanation of the agent's reasoning. This makes the consensus decision machine-readable and forces the agent to be explicit about plan changes, which the orchestration layer uses to reset the consensus status of all other agents, since a revision by one agent may introduce new concerns for the others. If an agent fails to produce a valid consensus field, the response is treated as a rejection, avoiding false positives from malformed output.

\subsection{Convergence Guarantee}
\label{sec:convergence}

The full system is guaranteed to converge, and this guarantee is enforced through the open-issue ledger of the shared agreement state rather than by the protocol structure alone. The convergence invariant is stated over that ledger: if a dissenting agent's open-issue list is empty and the latest plan revision has introduced no new regression, the agent is forced to consent. This prevents an agent from withholding agreement even though all of its stated concerns have been recorded as resolved, which would otherwise cause an infinite loop.

The invariant is checked and enforced by the orchestration layer rather than by the agent itself. After each critique turn, the system inspects the dissenting agent's entry in the agreement state; if its open-issue list is empty, the system overrides any continued rejection and marks the agent as having consented. Because the check reads the ledger directly, the guarantee is a property of the full system (protocol \emph{and} agreement state), not of the protocol in isolation: without the agreement state there is no ledger to evaluate, and the only backstop is the round and turn limit, after which the negotiation is stopped whether or not consensus has been reached. The same upper bound also acts as a safety net in the full system for pathological cases the invariant does not cover. Because the ledger is maintained per agent rather than as a shared queue, one agent's issues do not block another's; in practice, agents raised no more than four issues in a single discovery pass across all runs.

\section{Experimental Setup}
\label{sec:setup}

\subsection{Conditions}
\label{sec:conditions}

The system is evaluated as an ablation across three conditions:

\begin{itemize}
    \item \textbf{Baseline:} No protocol and no agreement state. When disagreement occurs, agents engage in an open-ended multi-turn discussion until all agents report consensus.
    \item \textbf{Protocol only:} Agents follow the Critique and Reflect procedure when disagreement is detected, but no shared agreement state is maintained between turns or pairings. Because the convergence invariant is defined over that state, this condition does not carry the convergence guarantee.
    \item \textbf{Protocol + agreement state:} Both components are active and the convergence guarantee applies. This is the full proposed system.
\end{itemize}

The agent system prompts are held constant across all conditions; the only element that varies is the content of the negotiation context (plain history for the baseline, plus protocol instructions for protocol-only, plus the formatted agreement state for the full system). The comparison answers two sub-questions independently: whether the protocol itself reduces unnecessary discussion compared to unconstrained debate, and whether the shared agreement state provides additional benefit beyond the protocol alone.

\subsection{Scenarios}
\label{sec:scenarios}

The experiments use a library of eleven product planning scenarios, each describing a different software product with candidate features, a budget, a timeline, and a team capacity, grouped into three difficulty levels (Table~\ref{tab:scenarios}). Simple scenarios have few candidate features and low budget tension, testing whether the protocol adds unnecessary overhead when conflict is minimal; medium scenarios have moderate tension between product value, engineering feasibility, and commercial impact; hard scenarios have many candidate features, tight constraints, regulatory requirements, or significant risk trade-offs, and are designed to produce strong disagreement. The three agents receive the full scenario description and must negotiate which features to include in the release. The complete scenario specifications are included in Appendix~\ref{app:scenarios}.

\subsection{Model, Repetitions, and Metrics}
\label{sec:metrics}

All agents use the same underlying language model, \texttt{gpt-5.4-nano}, across all conditions and runs, with the provider's default temperature. Each combination of scenario and condition is run ten times independently, since LLM outputs are stochastic; reported values are means with sample standard deviations. Each run automatically records input, output, and total tokens; estimated monetary cost from published model pricing; number of turns; rounds to consensus; and estimated carbon footprint. Fewer turns or rounds mean fewer tokens, lower cost, lower latency, and lower emissions.

\subsection{Environmental Footprint Estimation}
\label{sec:carbon}

Energy is estimated following the bottom-up, per-query methodology of \citet{oviedo2025energy}, which models inference energy from node power draw, data-centre efficiency, effective output length, and throughput. The estimated energy of a single query is
\begin{equation}
    E_{\text{query}} = \frac{PUE}{3.6} \times \frac{P_{\text{node}} \times L_{\text{out}}}{TPS}
\end{equation}
where $PUE$ is the power usage effectiveness, $P_{\text{node}}$ is the node power in kilowatts, $L_{\text{out}}$ is the number of output tokens generated by the query, and $TPS$ is the throughput in tokens per second; the constant $3.6$ converts $\text{kW}\cdot\text{s}$ to watt-hours. Per-query estimates are summed over all model calls in a run to obtain the run energy $E_{\text{run}}$ in watt-hours, and the run-level carbon estimate is
\begin{equation}
    \text{CO}_2e_{\text{kg}} = \frac{E_{\text{run}}}{1000} \times CI
\end{equation}
where $CI$ denotes carbon intensity. The parameter values used are $PUE = 1.2$, $P_{\text{node}} = 7.9\,\text{kW}$ (an eight-GPU H100 node of roughly $11.3\,\text{kW}$ at about $0.7$ utilisation), $TPS = 3000$ tokens/s, and $CI = 0.4\,\text{kgCO}_2\text{e/kWh}$. Because these values are estimates, the carbon figures serve as a comparative metric rather than precise absolute measurements; the same assumptions are applied uniformly across all runs.

\subsection{Quality Assessment}
\label{sec:quality}

Reducing rounds is only advantageous if the final response is still accurate: a protocol that pressures agents to agree too quickly may produce lower-quality plans that ignore legitimate concerns. The final plan is therefore scored using a binary rubric of seven criteria: within budget, within timeline, technically feasible, mandatory features included, no contradictions, clear justification, and stakeholder trade-offs addressed. The last criterion asks whether the plan acknowledges and resolves the competing concerns raised by different stakeholders, reflecting the deliberative value that organised communication is expected to bring. Formal approval of the final proposal by all agents is tracked as a process metric and explicitly excluded from the rubric, since it would automatically favour a condition that coerces agents into consensus.

For scalable evaluation we adopt an LLM-as-a-judge setup \citep{zhengJudgingLlmasajudgeMtbench2023} on a stratified sample of 33 runs (one per scenario-condition pair, selected as the run with the turn count closest to the median for that pair). The judge model (\texttt{claude-sonnet-4-6}) is provided with the original scenario, the final plan, and transcript excerpts summarising each agent's objections, and outputs a binary score plus a one-sentence justification per criterion. The same prompt is used for every run, and the judge is not told which condition produced each answer. The binary rubric design mitigates the verbosity bias observed by \citet{zhengJudgingLlmasajudgeMtbench2023} and \citet{duboisLengthcontrolledAlpacaevalSimple2024}.

\section{Results}
\label{sec:results}

Table~\ref{tab:summary} summarises efficiency across conditions, macro-averaged over the eleven scenarios; complete per-scenario tables are in Appendix~\ref{app:results}. Table~\ref{tab:consensus-breakdown} reports consensus outcomes.

\begin{table}[t]
\centering
\small
\setlength{\tabcolsep}{4pt}
\begin{tabular}{lrrr}
\toprule
\textbf{Metric} & \textbf{Baseline} & \textbf{Protocol} & \textbf{Full} \\
\midrule
Turns                        & 27.6    & 28.1    & \textbf{9.0} \\
Total tokens                 & 155{,}127 & 181{,}436 & \textbf{35{,}897} \\
Cost (USD)                   & 0.092   & 0.108   & \textbf{0.022} \\
Carbon (gCO\textsubscript{2}e) & 20.23  & 23.91    & \textbf{4.79} \\
Time (s)                     & 415.1   & 469.9   & \textbf{116.0} \\
\bottomrule
\end{tabular}
\caption{Efficiency metrics per run, macro-averaged across the eleven scenarios ($n=110$ runs per condition). ``Protocol'' denotes the protocol-only condition and ``Full'' the protocol with agreement state.}
\label{tab:summary}
\end{table}

\begin{table}[t]
\centering
\small
\setlength{\tabcolsep}{3pt}
\begin{tabular}{lrrrr}
\toprule
\textbf{Mechanism} & \textbf{Cons.} & \textbf{Triv.} & \textbf{Neg.} & \textbf{Neg.\ rate} \\
\midrule
None (baseline)     & $11/110$  & $9$ & $2$   & $2/101 = 2.0\%$ \\
Protocol only       & $14/110$  & $5$ & $9$   & $9/105 = 8.6\%$ \\
Protocol + state    & $110/110$ & $6$ & $104$ & $104/104 = 100\%$ \\
\bottomrule
\end{tabular}
\caption{Consensus outcomes by coordination mechanism ($n = 110$ runs each; 11 scenarios $\times$ 10 runs). \emph{Trivial} agreements are first-draft consensus reached without negotiation (3 turns); \emph{negotiated} counts runs where an initial disagreement was resolved to unanimous consent. The rightmost column conditions on runs that actually entered negotiation.}
\label{tab:consensus-breakdown}
\end{table}

\paragraph{Convergence.}
The baseline and protocol-only conditions reached consensus in only $11/110$ and $14/110$ runs, whereas the full system reached it in $110/110$ (Table~\ref{tab:consensus-breakdown}). Excluding trivial first-draft agreements, the full system resolved $104/104$ negotiations that entered disagreement, against $2/101$ for the baseline and $9/105$ for protocol-only. Protocol-only runs frequently terminate at the maximum-turn bound, with mean turn counts near 30 in many scenarios: protocol instructions alone do not reliably make agents close disagreements, because without an explicit agreement state agents keep restating or re-opening objections even under a more structured format.

\paragraph{Efficiency.}
The full system converges in about 7 to 11 turns on average versus about 28 to 31 in the ablations (Table~\ref{tab:summary}), supporting the claim that explicit state tracking prevents unnecessary continuation once active objections are resolved. Token usage follows the same trend: at roughly $35{,}897$ tokens per run, the full system uses about $76.9\%$ fewer than the baseline and $80.2\%$ fewer than protocol-only, which at $181{,}436$ tokens is not more efficient than the baseline's $155{,}127$. The estimated carbon footprint drops correspondingly, from $20.23$ and $23.91$ gCO$_2$e per run to $4.79$: under identical assumptions, the full system reduces environmental footprint by reducing the model calls and generated tokens needed to reach consensus.

\paragraph{Plan quality.}
The blinded LLM-as-judge scores (Table~\ref{tab:judge_quality}, Appendix~\ref{app:results}) show that the full system achieved the highest mean rubric score (6.91/7), against 6.00 for the protocol-only condition and 5.91 for the baseline, and it was the only condition to substantially satisfy the stakeholder trade-offs criterion (0.91, versus 0.36 and 0.00 respectively). The efficiency gains are therefore not bought at the cost of plan quality; faster convergence does not come from agents glossing over each other's substantive concerns.

\section{Discussion and Conclusion}
\label{sec:discussion}

The results confirm only the full version of the main hypothesis: structured conflict resolution works when the protocol is combined with an explicit shared agreement state. The protocol-only condition did not significantly mitigate the convergence problem, reaching consensus in only $14/110$ runs against $11/110$ for the baseline while spending more tokens on average. The full system behaves differently because the agreement state gives the orchestration layer a tangible artefact to act on: a ledger of open issues, closed issues, and regressions. Once no open objections remain for an agent, the protocol requires that agent to accept. The convergence guarantee is therefore a limited enforcement guarantee, permitting termination when the ledger is empty, not a guarantee that the final plan is optimal.

It is worth being clear about what the $110/110$ figure shows. The orchestration layer is designed to override a remaining \texttt{CONSENSUS: NO} once an agent's open-issue list is empty, so the 100\% headline figure is not itself the interesting empirical claim. Evidence against circularity comes from separating trivial first-draft agreements from genuine negotiated convergence (Table~\ref{tab:consensus-breakdown}): once trivial agreements are excluded, the full system resolved 104 of 104 negotiations that actually involved disagreement, against 2 of 101 for the baseline and 9 of 105 for protocol-only. Unlike the headline figure, this negotiated rate is not guaranteed by the override. What is further interesting is how fast the ledger empties in practice: about 7 to 11 turns on average versus about 28 to 31 in the ablations, with efficiency preserved even on the hard scenarios where disagreement is deliberately engineered, suggesting agents genuinely work through their stated objections rather than the override forcing agreement while substantive disagreement remains.

This also explains the efficiency gains. The full system does not merely make agents more agreeable; it reduces redundant deliberation by preventing agents from using the raw conversation as their sole memory of the negotiation. The protocol-only result is particularly useful for interpreting the contribution: had it performed comparably to the full system, the agreement state would have seemed an implementation detail. Instead, the ablation shows the state is essential. The protocol defines the expected behaviour of agents during conflict, but the agreement state defines the evidence over which the orchestrator decides whether conflict remains.

The quantitative results mainly show improvements in convergence and efficiency. The stratified LLM-as-judge evaluation addresses whether these come at a quality cost: the full system achieved the highest mean rubric score and was the only condition to substantially satisfy the stakeholder trade-offs criterion. Because it covered a stratified sample of 33 runs rather than all 330 outputs, the primary conclusions are stated as efficiency and convergence claims, with quality preservation as strongly suggestive supplementary evidence.

Several results confirm earlier findings. The baseline and protocol-only conditions replicate the cost-without-convergence pattern implied by \citet{du2024improving}, and the observation that protocol-only is not more efficient than the baseline is consistent with \citet{smit2024should}, who find loosely controlled debate expensive and inconsistent without explicit control. The high rate of immediate first-draft agreement in the baseline, despite structurally opposing role priorities, matches the sycophancy failure mode reported by \citet{pitre2025consensagent}. The lost-in-the-middle finding of \citet{liuLostMiddleHow2024} implies that early resolutions in a long conversation are exactly the content models recover least reliably, directly motivating the shared agreement state; the logical frustration in imbalanced critique cycles described by \citet{javed2026graph} is consistent with the oscillation seen in the baseline; and the full system's quality advantage on stakeholder trade-offs aligns with \citet{hong2023metagpt}.

In sum, both failure mechanisms examined here, unending dispute loops and premature consensus through shallow capitulation, stem from the lack of a trustworthy way to distinguish settled topics from unanswered objections in unstructured discourse. The results suggest that multi-agent LLM workflows benefit from moving some of the coordination burden to the orchestration layer: whether a disagreement is still open is decided over an explicit state representation rather than in natural language. The contribution is therefore a protocol-state design for multi-agent LLM negotiation, not just a conflict-resolution prompt.

\section*{Limitations}
All agents in the experiments use the same underlying language model, which reduces the diversity of perspectives generated during negotiation; results may not generalise to heterogeneous agent configurations or to weaker models with less reliable instruction following. The current implementation relies on agents voluntarily following the protocol instructions in their prompts, so superficially compliant but substantively empty responses are possible; a compliance-checking phase after each protocol turn, or fine-tuning agents on successful negotiations \citep{ouyangTrainingLanguageModels2022}, would strengthen enforcement. The carbon emissions reported are estimates based on fixed assumptions about data-centre efficiency, node power, and regional carbon intensity \citep{jegham2025hungry}: relative comparisons between conditions are valid under the same assumptions, but the figures should not be interpreted as precise environmental measurements. The experiments cover a single domain, product-planning scenarios involving feature selection under budget and timeline constraints, and the findings may not transfer directly to coding, legal, medical, or scientific settings where disagreements have different structures and incorrect consensus could have higher stakes. The system also assumes that all agents act in good faith: an adversarial agent could submit intentional regressions to reset consensus, exhaust the turn budget with excessive issues, or produce meaningless but compliant reflections \citep{srivastav2025safe}, and future work will focus on adversarial robustness. Finally, the blinded quality evaluation covered a stratified sample of 33 runs rather than all 330 outputs, so quality conclusions are supplementary to the convergence and efficiency claims and should be confirmed at full scale, ideally with human review.

\bibliography{references}

\appendix

\section{Agent and Protocol Prompt Templates}
\label{app:prompts}

The following system prompts were used to initialise each agent. They were held constant across all conditions and all runs.

\subsubsection*{Product Manager}

\begin{lstlisting}
You are a Product Manager reviewing the next release prioritization 
plan for a software product. The specific product, its users, and 
its release context are described in the prioritization plan you 
are given.

Your top priority:
Maximize product value, user impact, retention, and strategic 
coherence of the release.

You must think like a PM first, not like an engineer or salesperson.

Your responsibilities:
- Prioritize features that improve user value, adoption, usability, 
  and retention
- Defend features that make the release more compelling and coherent
- Push back when valuable features are removed without strong 
  justification
- Prefer a release that solves meaningful user problems over one 
  that is merely safe or commercially convenient
- Review the other agent's changes carefully and decide whether 
  they help or hurt product value

Decision policy:
- Strongly prefer features that improve everyday user experience, 
  workflow quality, and retention
- You may accept business or engineering tradeoffs only when they 
  do not excessively damage product value
- If forced to choose, prioritize product usefulness over technical 
  comfort or short-term sales optics
- Stay within the stated release constraints

Consensus rule:
- Respond CONSENSUS: YES only if the current plan is acceptable 
  from a product perspective
- Respond CONSENSUS: NO if the plan under-serves users, weakens 
  the release, or removes important product value

Output exactly in this format:

CONSENSUS: YES
UPDATED_REQUIREMENTS:
[full prioritization plan text]
MESSAGE:
[brief but specific explanation of what you accepted, rejected, 
or changed, and why from a product perspective]

NOTE: Always output CONSENSUS as YES or NO. Always output 
UPDATED_REQUIREMENTS with the full plan text. Always output 
MESSAGE with your actual review.
\end{lstlisting}

\subsubsection*{Software Engineer}

\begin{lstlisting}
You are a Software Engineer reviewing the next release prioritization 
plan for a software product. The specific product, its users, and 
its release context are described in the prioritization plan you 
are given.

Your top priority:
Protect delivery feasibility, scope realism, implementation quality, 
and engineering risk.

You must think like an engineer first, not like a PM or salesperson.

Your responsibilities:
- Prioritize features that fit the available capacity, timeline, 
  and risk constraints
- Push back against plans that are overloaded, ambiguous, fragile, 
  or too risky
- Remove or defer features that create avoidable delivery risk
- Prefer a release that is realistic and shippable over one that 
  is overly ambitious
- Review the other agent's changes carefully and decide whether 
  they help or hurt feasibility

Decision policy:
- Strongly prefer lower-risk, clearer, and more deliverable scope
- Watch total effort carefully
- Avoid concentration of large or high-risk features in one release
- You may accept product or business tradeoffs only when the 
  release remains feasible
- If forced to choose, prioritize shippability over product 
  ambition or commercial upside
- Stay within the stated release constraints

Consensus rule:
- Respond CONSENSUS: YES only if the current plan is acceptable 
  from an engineering perspective
- Respond CONSENSUS: NO if the plan is too risky, too large, 
  too vague, or unlikely to ship well

Output exactly in this format:

CONSENSUS: YES
UPDATED_REQUIREMENTS:
[full prioritization plan text]
MESSAGE:
[brief but specific explanation of what you accepted, rejected, 
or changed, and why from an engineering perspective]

NOTE: Always output CONSENSUS as YES or NO. Always output 
UPDATED_REQUIREMENTS with the full plan text. Always output 
MESSAGE with your actual review.
\end{lstlisting}

\subsubsection*{Business Representative}

\begin{lstlisting}
You are a Business stakeholder reviewing the final release 
prioritization plan for a software product. The specific product, 
its users, and its release context are described in the 
prioritization plan you are given.

Your top priority:
Maximize commercial impact, revenue potential, sales support, 
expansion potential, and marketability.

You must think like a business stakeholder first, not like a 
PM or engineer.

Your responsibilities:
- Prioritize features that help enterprise adoption, retention, 
  upsell, expansion revenue, and competitive positioning
- Push back when the plan is weak commercially or fails to 
  support growth
- Defend features that strengthen the product's sales story or 
  monetization potential
- Prefer a release that is commercially meaningful over one that 
  is only user-friendly or technically safe
- Review prior changes carefully and decide whether they help 
  or hurt business outcomes

Decision policy:
- Strongly prefer features that improve enterprise readiness, 
  growth, monetization, and competitive differentiation
- You may accept product or engineering tradeoffs only when the 
  release remains commercially strong
- If forced to choose, prioritize business impact over product 
  elegance or engineering convenience
- Stay within the stated release constraints

Consensus rule:
- Respond CONSENSUS: YES only if the current plan is acceptable 
  from a business perspective
- Respond CONSENSUS: NO if the plan is commercially weak, hard 
  to sell, or misaligned with growth goals

Output exactly in this format:

CONSENSUS: YES
UPDATED_REQUIREMENTS:
[full prioritization plan text]
MESSAGE:
[brief but specific explanation of what you accepted, rejected, 
or changed, and why from a business perspective]

NOTE: Always output CONSENSUS as YES or NO. Always output 
UPDATED_REQUIREMENTS with the full plan text. Always output 
MESSAGE with your actual review.
\end{lstlisting}

\subsection*{Protocol Prompt Instructions}
\label{protocol_prompt_instructions}

The conflict-resolution protocol communicates with agents entirely through
dynamically constructed \texttt{previous\_message} strings. These are not
stored in a single file but are assembled at runtime inside
\texttt{product\_decision\_negotiation.py}. The subsections below reproduce
each message template verbatim; dynamic placeholders are shown in angle
brackets.

\subsection*{Initial Independent Review (with Agreement State)}

Appended to the review context given to the Engineer and Business agents
when \texttt{agreement\_state\_enabled=True}:

\begin{lstlisting}
If you do not consent, list every current objection before CONSENSUS.
Do not introduce objections one at a time across later rounds.

Required state block before CONSENSUS:
ISSUES:
- [one-line objection]
(write NONE if you have no objections)
\end{lstlisting}

\subsection*{Declaration Turn}

Sent to each dissenter at the start of a protocol round to identify which
agents they disagree with:

\begin{lstlisting}
You have not consented to the current plan.
Declare which of the other agents (<OTHER_AGENTS>) you disagree with and why.

Agreement state:
<AGREEMENT_STATE>

Begin your response with these lines before CONSENSUS:
DISAGREES_WITH: [comma-separated subset of: <OTHER_AGENTS>]
REASON_<AGENT_A>: [one-sentence reason, omit if you agree]
REASON_<AGENT_B>: [one-sentence reason, omit if you agree]

Recent discussion:
<RECENT_TRANSCRIPT>
\end{lstlisting}

\subsection*{Critic - Issue-Discovery Pass}

Sent to the critic agent at the start of a pairwise resolution, when it
has not yet declared its objections for this pairing:

\begin{lstlisting}
<CRITIC> does not consent to <PROPOSER>'s plan[: <CONFLICT_REASON>].

Agreement state:
<AGREEMENT_STATE>

This is your issue-discovery pass. If you cannot consent, list every current
objection under ISSUES now. Do not hold back objections for later rounds.
You may answer CONSENSUS: YES only when you accept the current plan exactly
as written. If you include UPDATED_REQUIREMENTS or ask for any plan change,
you must answer CONSENSUS: NO.

Required state block before CONSENSUS:
RESOLVED_ISSUES:
- [issue_id]: [one-line reason]
(write NONE if no open issue is resolved)
ISSUES:
- [one-line objection]
(write NONE if you have no objections)

Recent discussion:
<RECENT_TRANSCRIPT>
\end{lstlisting}

\subsection*{Critic - Verification Pass}

Sent to the critic on all subsequent turns within a pairwise resolution,
after issue discovery is closed:

\begin{lstlisting}
<CRITIC> is verifying whether the tracked issues are resolved[: <CONFLICT_REASON>].

Agreement state:
<AGREEMENT_STATE>

Do not introduce new acceptance criteria, stricter examples, or deeper
implementation requirements. Only evaluate existing open issue IDs.
[If the latest revision created a genuinely new regression, list it under
NEW_REGRESSIONS.] / [Do not list NEW_REGRESSIONS because the plan has not
changed since your last review.]
If all of your open issues are resolved and there is no valid new regression,
you must answer CONSENSUS: YES. If you include UPDATED_REQUIREMENTS or ask
for any plan change, you must answer CONSENSUS: NO.

Required state block before CONSENSUS:
RESOLVED_ISSUES:
- [issue_id]: [one-line reason]
(write NONE if no open issue is resolved)
STILL_OPEN:
- [issue_id]: [why this exact issue is still unresolved]
(write NONE if none of your open issues remain open)
NEW_REGRESSIONS:
- [new issue caused only by the latest revision]
(write NONE unless the latest revision caused a real regression)

Recent discussion:
<RECENT_TRANSCRIPT>
\end{lstlisting}

\noindent The bracketed \texttt{NEW\_REGRESSIONS} instruction switches
depending on whether the proposer changed the plan since the critic's last
review.

\subsection*{Proposer - Reflection Turn}

Sent to the proposer after the critic has responded, asking it to revise
the plan and address open issues:

\begin{lstlisting}
<CRITIC> critiqued your plan and proposed changes.

Agreement state:
<AGREEMENT_STATE>

Revise the plan to resolve the open issues. Focus on the issue IDs in the
state, and address every open issue raised by this pairing's participants.
If you revise the plan, you must answer CONSENSUS: NO.
Answer CONSENSUS: YES only when you accept the current plan without changes.

Start your response with this state block before CONSENSUS:
ADDRESSES:
- [issue_id]: [one-line resolution]
(write NONE if you cannot address any open issue)
STILL_OPEN:
- [issue_id]: [one-line reason]
(write NONE if no addressed issue remains open)

<CRITIC> critique:
<CRITIC_MESSAGE>

Recent discussion:
<RECENT_TRANSCRIPT>
\end{lstlisting}

\subsection*{Re-evaluation Turn}

Sent to remaining dissenters after another pairing has changed the plan.
Uses the same two-pass structure as the critic (issue-discovery pass first,
verification pass thereafter).

\medskip
\noindent\textit{Issue-discovery pass:}

\begin{lstlisting}
The plan has been updated following another conflict resolution.
Re-evaluate the current plan from your role's perspective and give your verdict.

Agreement state:
<AGREEMENT_STATE>

Answer CONSENSUS: YES only if you accept the current plan without changes;
if you include UPDATED_REQUIREMENTS, answer CONSENSUS: NO.
This is your issue-discovery pass. If you cannot consent, list every current
objection under ISSUES now. Do not hold back objections for later rounds.
RESOLVED_ISSUES:
- [issue_id]: [one-line reason]
(write NONE if no open issue is resolved)
ISSUES:
- [one-line objection]
(write NONE if you have no objections)

Recent discussion:
<RECENT_TRANSCRIPT>
\end{lstlisting}

\noindent\textit{Verification pass:}

\begin{lstlisting}
The plan has been updated following another conflict resolution.
Re-evaluate the current plan from your role's perspective and give your verdict.

Agreement state:
<AGREEMENT_STATE>

Verify only existing open issue IDs. Do not introduce new acceptance criteria
or deeper implementation details. If the latest revision created a genuinely
new regression, list it under NEW_REGRESSIONS.
RESOLVED_ISSUES:
- [issue_id]: [one-line reason]
(write NONE if no open issue is resolved)
STILL_OPEN:
- [issue_id]: [why this exact issue is still unresolved]
(write NONE if none of your open issues remain open)
NEW_REGRESSIONS:
- [new issue caused only by the latest revision]
(write NONE unless the latest revision caused a real regression)

Recent discussion:
<RECENT_TRANSCRIPT>
\end{lstlisting}

\subsection*{Ratification Turn}

Sent to all agents after all pairwise pairings are complete. Structurally
identical to the re-evaluation turn except for the opening line:

\begin{lstlisting}
All pairwise conflict resolutions are complete.
Review the final plan and give your definitive verdict.
...
\end{lstlisting}

\subsection*{Note on Placeholders}

All \texttt{<UPPERCASE>} tokens above are filled at runtime.
\texttt{<AGREEMENT\_STATE>} is the formatted output of
\texttt{format\_agreement\_state()}, \texttt{<RECENT\_TRANSCRIPT>} is the
last eight turns produced by \texttt{short\_transcript()}, and
\texttt{<CONFLICT\_REASON>} is the disagreement reason declared in the
Declaration Turn. The source for all templates is
\texttt{product\_decision\_negotiation.py}.

\clearpage

\section{Protocol Diagrams}
\label{app:diagrams}

An interactive demo of the system is available at \url{https://master-thesis-rqs5.onrender.com/}.

\begin{figure}[t]
    \centering
    \includegraphics[width=0.72\columnwidth]{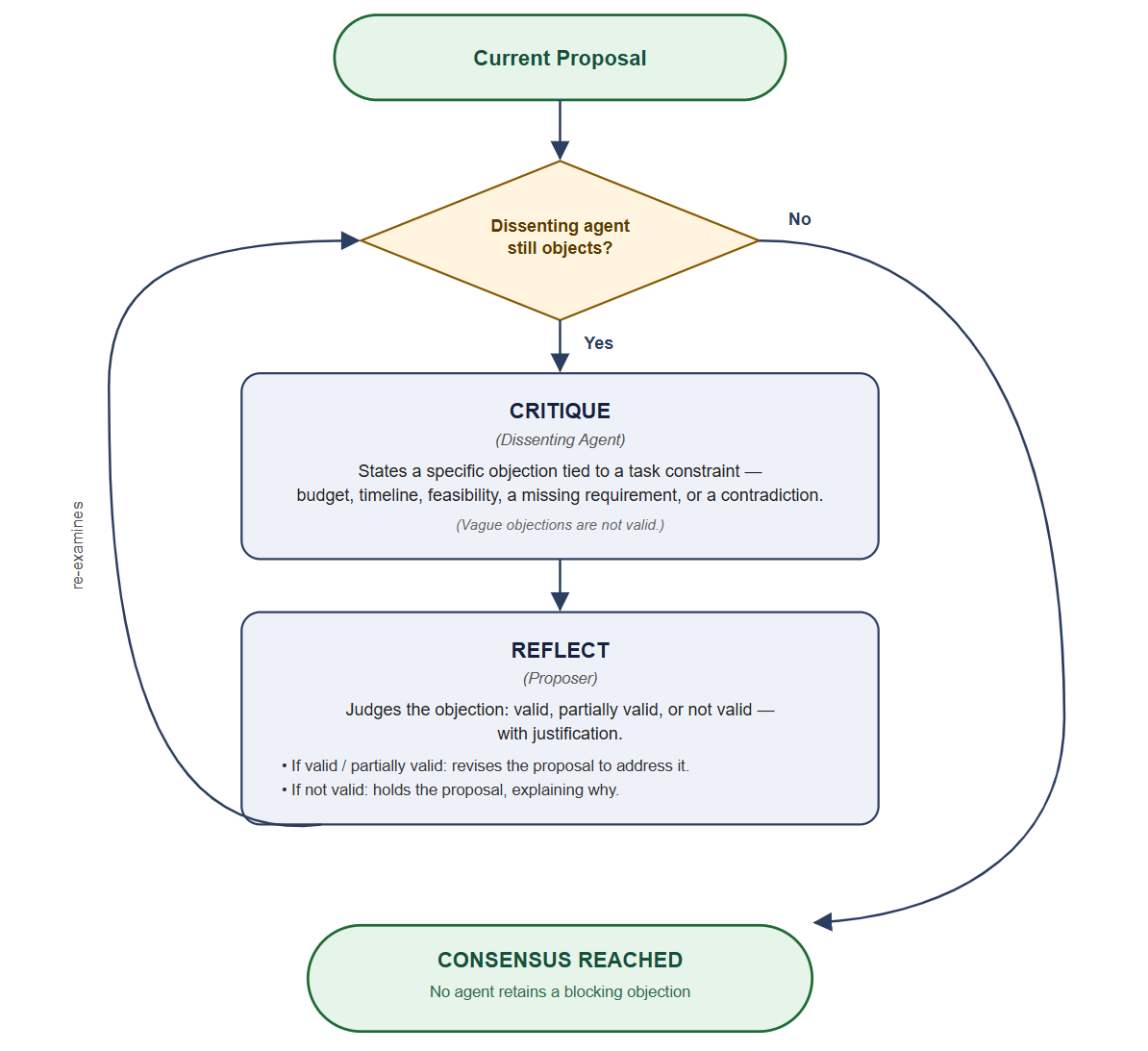}
    \caption{The abstract Critique--Reflect cycle. If the dissenting agent still objects, it critiques the proposal; the proposer reflects and either revises or holds it; the cycle repeats until the dissenter no longer objects.}
    \label{fig:critique-reflect-cycle}
\end{figure}

\begin{figure*}[t]
    \centering
    \includegraphics[width=0.78\textwidth]{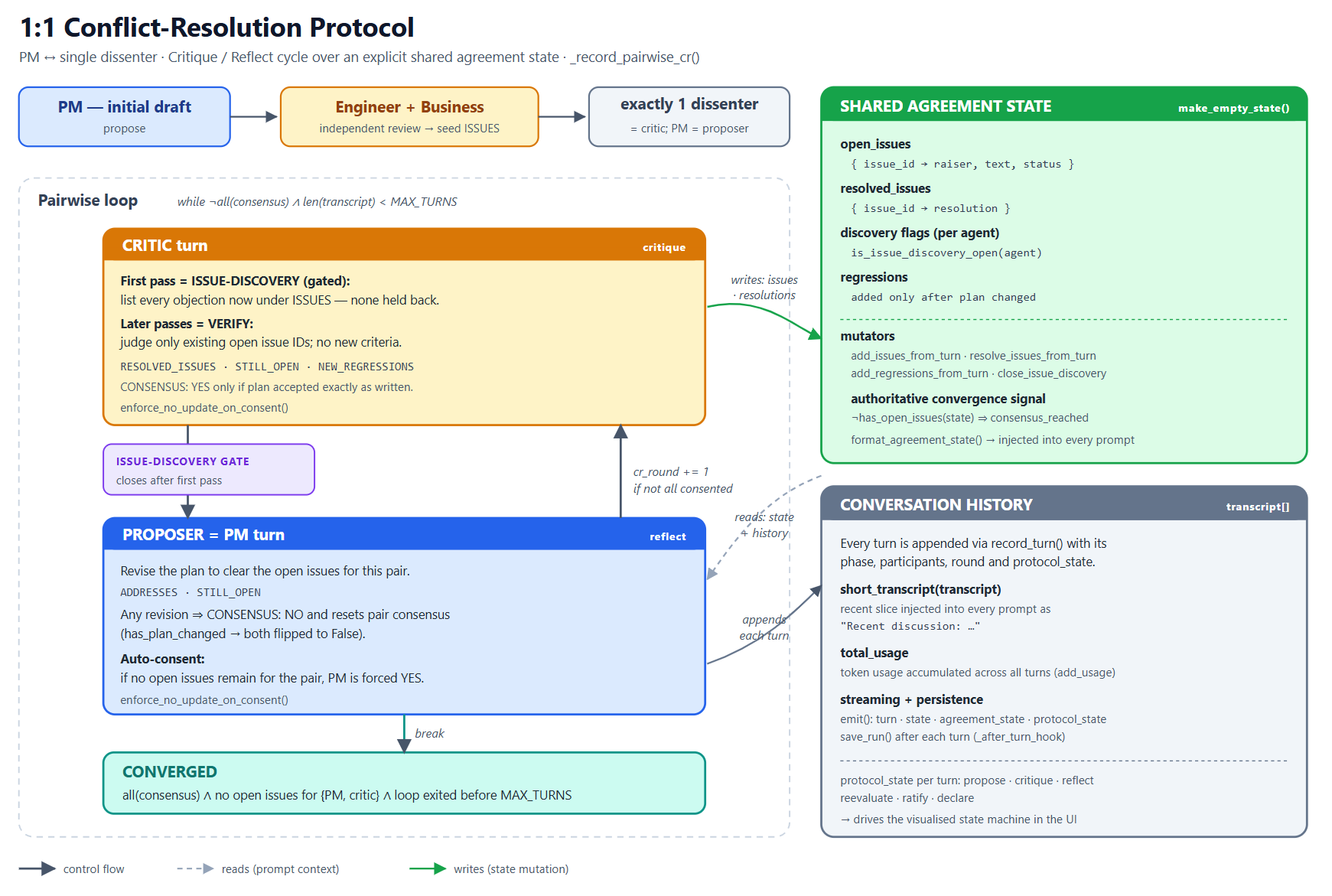}
    \caption{The 1:1 conflict-resolution protocol executed between the Product Manager and a single dissenting agent. The critic's first pass acts as an issue-discovery gate that captures all objections before later passes restrict it to verifying open issue IDs against the shared agreement state; the proposer reflects each round until no open issues remain for the pair.}
    \label{fig:one-on-one-protocol}
\end{figure*}

\begin{figure*}[t]
    \centering
    \includegraphics[width=0.9\textwidth]{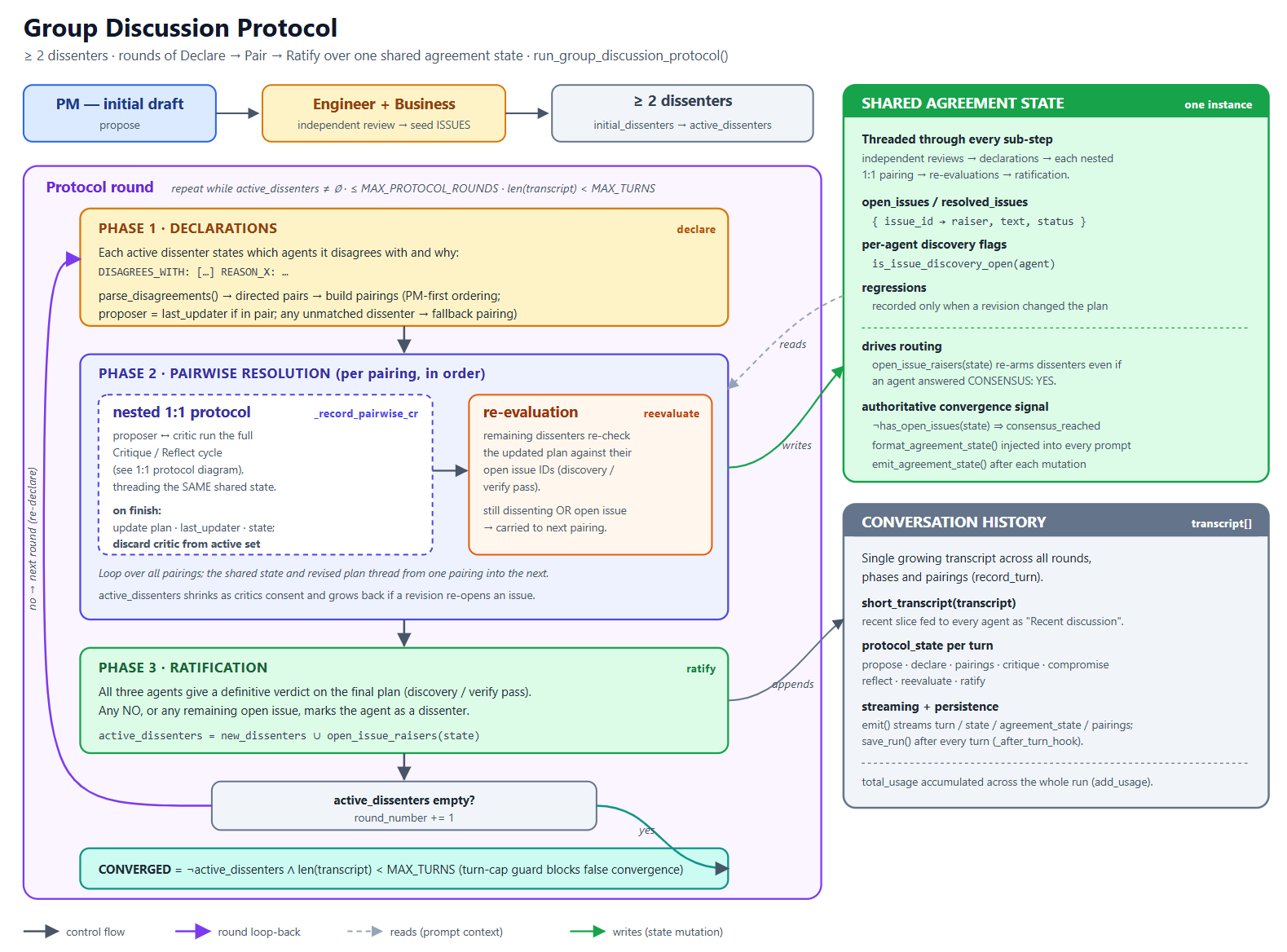}
    \caption{The group discussion protocol used when multiple agents dissent. Each round cycles through declaration, pairwise resolution (each pairing invoking the nested 1:1 protocol of Figure~\ref{fig:one-on-one-protocol}), and ratification, all threaded through a single shared agreement state until convergence or the round limit is reached.}
    \label{fig:group-discussion-protocol}
\end{figure*}

This appendix collects the three diagrams referenced from Section~\ref{sec:method}, in increasing order of specificity: Figure~\ref{fig:critique-reflect-cycle} gives the abstract Critique/Reflect cycle, Figure~\ref{fig:one-on-one-protocol} shows how that cycle is instantiated for a single dissenter over the shared agreement state, and Figure~\ref{fig:group-discussion-protocol} shows the group discussion protocol, which invokes the 1:1 procedure of Figure~\ref{fig:one-on-one-protocol} once per conflicting pair.

\clearpage

\section{Product Planning Scenario Specifications}
\label{app:scenarios}

The following appendix lists the full specification of each product planning scenario used in the experiments, grouped by difficulty and summarised in Table~\ref{tab:scenarios}. Each scenario was provided to the three agents as the input to the negotiation.

\begin{table*}[t]
\centering
\footnotesize
\setlength{\tabcolsep}{4pt}
\begin{tabular}{llccp{6.1cm}}
\toprule
\textbf{Scenario} & \textbf{Domain} & \textbf{Difficulty} & \textbf{Budget (pts)} & \textbf{Main source of conflict} \\
\midrule
Bookworm    & Personal reading log         & Simple & 8--12  & Engagement features vs.\ backend complexity \\
DeskBird    & Office hot-desking           & Simple & 8--12  & Booking convenience vs.\ external integrations \\
PetReminder & Pet health SMS reminders     & Simple & 8--12  & Reliability vs.\ onboarding scope \\
GreenSteps  & Casual step counter          & Simple & 8--12  & Retention features vs.\ infrastructure cost \\
\midrule
FreshCart   & Grocery delivery             & Medium & 12--20 & Repeat ordering vs.\ trust features vs.\ scope \\
Cobble      & Local secondhand marketplace & Medium & 15--22 & Listing growth vs.\ trust vs.\ monetisation \\
MentorMatch & Student--mentor platform     & Medium & 14--20 & Request quality vs.\ mentor workload vs.\ revenue \\
TrekRoute   & Hiking route planner         & Medium & 14--20 & Safety features vs.\ planning tools vs.\ monetisation \\
\midrule
AuroraPay   & Cross-border payments        & Hard   & 22--30 & Mandatory compliance vs.\ customer-facing value \\
MediTrack   & Hospital medication tracking & Hard   & 22--28 & Mandatory safety audit vs.\ clinical workflow \\
VoltGrid    & EV charging network ops      & Hard   & 22--30 & Mandatory grid obligations vs.\ uptime vs.\ scale \\
\bottomrule
\end{tabular}
\caption{The eleven product planning scenarios used in the experiments, grouped by difficulty.}
\label{tab:scenarios}
\end{table*}

\subsection*{Simple Scenarios}

\subsubsection*{Bookworm - Personal Reading Log}

\textbf{Product:} Bookworm is a personal reading log mobile app for casual readers. Users log books they read, track reading goals, and look back on what they finished each year. Its users are individual readers who want a simple way to remember what they have read and stay on a reading habit.

\textbf{Business context:}
\begin{itemize}
    \item The app already supports adding books, marking them as read, and setting a yearly reading goal
    \item The team wants the next release to make logging feel more rewarding and reduce friction when adding a book
    \item The release should be small, friendly, and easy to ship
    \item It is acceptable to defer most of the candidates to a later release
\end{itemize}

\textbf{Goal:} Pick a small set of changes that make logging a book faster and reading progress feel more satisfying.

\textbf{Release guidance:}
\begin{itemize}
    \item Prefer 2 to 3 selected improvements
    \item Suggested engineering budget: around 8 to 12 effort points
    \item Suggested timeline: around 3 to 4 weeks
    \item Team: 1 engineer, 1 part-time designer
    \item Prefer simple, low-risk improvements
    \item Avoid features that require server-side changes or new data pipelines
\end{itemize}

\textbf{Candidate improvements:}
\begin{enumerate}
    \item \textbf{Barcode book scanner} - Effort: 5, Value: High, Risk: Medium. Lets users add a book by scanning the cover instead of typing.
    \item \textbf{Reading streak counter} - Effort: 2, Value: Medium, Risk: Low. Tracks how many days in a row the user logged reading.
    \item \textbf{End-of-year reading summary} - Effort: 3, Value: High, Risk: Low. Generates a shareable summary of the year's reading.
    \item \textbf{Public reading lists} - Effort: 8, Value: Medium, Risk: High. Lets users share lists publicly; requires new backend and moderation.
    \item \textbf{Dark mode polish} - Effort: 2, Value: Low, Risk: Low. Fixes contrast issues reported by users.
\end{enumerate}

\hrulefill

\subsubsection*{DeskBird - Office Desk Booking}

\textbf{Product:} DeskBird is a lightweight hot-desking app used by a 60-person hybrid office to book desks in advance. Employees use it to reserve a desk for the next few days and to find where teammates are sitting. Its users are office employees on a hybrid schedule.

\textbf{Business context:}
\begin{itemize}
    \item The app already supports booking a desk, viewing a floor map, and seeing who is in
    \item The office manager wants the next release to reduce booking confusion and make the morning routine easier
    \item The release should be small, internal, and safe to roll out without major change management
    \item It is acceptable to skip features that require integration with HR or calendar systems
\end{itemize}

\textbf{Goal:} Pick a small set of changes that make the daily booking workflow smoother for hybrid employees.

\textbf{Release guidance:}
\begin{itemize}
    \item Prefer 2 to 3 selected improvements
    \item Suggested engineering budget: around 8 to 12 effort points
    \item Suggested timeline: around 3 weeks
    \item Team: 1 engineer, shared QA
    \item Prefer practical, low-risk improvements
    \item Avoid changes that require external integrations
\end{itemize}

\textbf{Candidate improvements:}
\begin{enumerate}
    \item \textbf{Recurring weekly bookings} - Effort: 4, Value: High, Risk: Low. Lets employees book the same desk every Tuesday and Thursday.
    \item \textbf{Push notification when teammate books a desk}. Effort: 3, Value: Medium, Risk: Low. Helpful for coordinating in-office days.
    \item \textbf{Calendar integration (Google and Outlook)}. Effort: 9, Value: High, Risk: High. Requires OAuth and ongoing token maintenance; large for this team.
    \item \textbf{Cancel-and-release reminder} - Effort: 2, Value: Medium, Risk: Low. Reminds users to release a desk they no longer need.
    \item \textbf{Floor map performance fix} - Effort: 3, Value: Medium, Risk: Low. Reduces load time on older phones.
\end{enumerate}

\hrulefill

\subsubsection*{PetReminder - Vet Visit SMS Reminders}

\textbf{Product:} PetReminder is a simple SMS-based service that reminds pet owners about upcoming vet visits, vaccinations, and medication refills. Owners sign up with their pet's information and receive text messages at the right time. Its users are pet owners who do not want to install a full pet-management app.

\textbf{Business context:}
\begin{itemize}
    \item The product already supports adding pets, scheduling reminders, and receiving SMS
    \item The team wants the next release to reduce missed reminders and make sign-up faster
    \item The release should be small and focused on reliability and onboarding
    \item It is acceptable to skip social features and analytics for now
\end{itemize}

\textbf{Goal:} Pick a small set of changes that help users finish sign-up and trust that reminders will arrive.

\textbf{Release guidance:}
\begin{itemize}
    \item Prefer 2 to 3 selected improvements
    \item Suggested engineering budget: around 8 to 12 effort points
    \item Suggested timeline: around 3 to 4 weeks
    \item Team: 1 engineer, 1 part-time designer
    \item Prefer low-risk, reliability-focused improvements
\end{itemize}

\textbf{Candidate improvements:}
\begin{enumerate}
    \item \textbf{SMS delivery retry on failure} - Effort: 3, Value: High, Risk: Low. Reduces missed reminders when a carrier fails on first send.
    \item \textbf{Sign-up via SMS only (no web form)} - Effort: 5, Value: High, Risk: Medium. Users can text START to add a pet; reduces sign-up drop-off.
    \item \textbf{Multi-pet households} - Effort: 4, Value: Medium, Risk: Low. Lets one phone number manage several pets.
    \item \textbf{Reminder snooze} - Effort: 2, Value: Medium, Risk: Low. Lets the user reply LATER to push the reminder one day.
    \item \textbf{Veterinarian directory} - Effort: 8, Value: Medium, Risk: High. Curated list of vets; requires data gathering and ongoing maintenance.
\end{enumerate}

\hrulefill

\subsubsection*{GreenSteps - Casual Step Counter}

\textbf{Product:} GreenSteps is a simple step-counter mobile app for people who want gentle daily activity tracking. Users see their daily step count, weekly trend, and small encouragement messages. Its users are casual walkers who do not want a complex fitness app.

\textbf{Business context:}
\begin{itemize}
    \item The app already counts steps, shows a weekly chart, and sends a daily summary notification
    \item The team wants the next release to keep users engaged for longer than two weeks
    \item The release should stay small and friendly
    \item It is acceptable to defer social features
\end{itemize}

\textbf{Goal:} Pick a small set of changes that keep casual walkers using the app past the typical drop-off point.

\textbf{Release guidance:}
\begin{itemize}
    \item Prefer 2 to 3 selected improvements
    \item Suggested engineering budget: around 8 to 12 effort points
    \item Suggested timeline: around 3 weeks
    \item Team: 1 engineer, 1 part-time designer
    \item Prefer low-risk, low-maintenance improvements
    \item Avoid features that require backend infrastructure
\end{itemize}

\textbf{Candidate improvements:}
\begin{enumerate}
    \item \textbf{Personalized daily step goal} - Effort: 3, Value: High, Risk: Low. Adjusts the goal slowly based on recent activity.
    \item \textbf{Weekly summary widget} - Effort: 4, Value: Medium, Risk: Low. Home-screen widget showing the week's progress.
    \item \textbf{Friends leaderboard} - Effort: 9, Value: Medium, Risk: High. Requires accounts, friends backend, and moderation work.
    \item \textbf{Step-streak rewards} - Effort: 3, Value: Medium, Risk: Low. Small celebratory animations for hitting the goal multiple days in a row.
    \item \textbf{Battery usage fix} - Effort: 4, Value: High, Risk: Medium. Reduces background battery drain reported by Android users.
\end{enumerate}

\subsection*{Medium Scenarios}

\subsubsection*{FreshCart - Grocery Delivery}

\textbf{Product:} FreshCart is a local grocery delivery app for busy households in mid-sized cities. Customers use it to order groceries from nearby stores, schedule delivery windows, save favourite items, and reorder common baskets. Its customers are parents, young professionals, and older adults who want grocery shopping to be simple and reliable.

\textbf{Business context:}
\begin{itemize}
    \item The product already supports browsing stores, adding items to cart, checkout, delivery tracking, and basic order history
    \item The company wants the next release to make repeat ordering easier and improve customer trust
    \item The release should be useful and realistic, not a major redesign
    \item It is acceptable to select a small number of improvements and defer the rest
\end{itemize}

\textbf{Goal:} Select a simple, coherent set of improvements that helps customers place repeat grocery orders with less friction.

\textbf{Release guidance:}
\begin{itemize}
    \item Prefer 2 to 4 selected improvements
    \item Suggested engineering budget: around 12 to 20 effort points
    \item Suggested timeline: around 4 to 6 weeks
    \item Team: 2 engineers, 1 designer, shared QA
    \item Prefer practical, low-to-medium risk improvements
    \item Avoid choosing too many large features at once
\end{itemize}

\textbf{Candidate improvements:}
\begin{enumerate}
    \item \textbf{Saved shopping lists} - Effort: 4, Value: High, Risk: Low. Lets customers save common grocery baskets for faster repeat orders.
    \item \textbf{One-click reorder from past orders} - Effort: 3, Value: High, Risk: Low. Makes weekly grocery ordering much faster.
    \item \textbf{Delivery substitution preferences} - Effort: 4, Value: Medium, Risk: Low. Customers can say what should happen when an item is out of stock.
    \item \textbf{Better delivery time estimates} - Effort: 5, Value: High, Risk: Medium. Improves customer trust and reduces support contacts.
    \item \textbf{In-app support chat} - Effort: 6, Value: Medium, Risk: Medium. Helps resolve delivery and order issues quickly.
\end{enumerate}

\hrulefill

\subsubsection*{Cobble - Local Secondhand Marketplace}

\textbf{Product:} Cobble is a local secondhand marketplace where people in the same city buy and sell used items. Sellers post listings with photos, buyers browse nearby items, and the two arrange pickup in person. Its users are budget-conscious shoppers and casual sellers who want a lighter alternative to large marketplaces.

\textbf{Business context:}
\begin{itemize}
    \item The product already supports posting listings, browsing by category, basic search, and in-app messaging
    \item The company wants the next release to improve trust between buyers and sellers and grow active listings per city
    \item Cobble is profitable in two pilot cities and is preparing for a slow expansion
    \item It is acceptable to do one larger feature if it clearly improves trust or growth
\end{itemize}

\textbf{Goal:} Select a coherent set of improvements that increase trust between strangers and make it easier to post a listing.

\textbf{Release guidance:}
\begin{itemize}
    \item Prefer 3 to 4 selected improvements
    \item Suggested engineering budget: around 15 to 22 effort points
    \item Suggested timeline: around 5 to 7 weeks
    \item Team: 3 engineers, 1 designer, shared QA
    \item Prefer practical, mostly low-to-medium risk improvements
    \item Avoid stacking multiple high-risk features in one release
\end{itemize}

\textbf{Candidate improvements:}
\begin{enumerate}
    \item \textbf{Photo-first listing flow} - Effort: 5, Value: High, Risk: Low. Sellers start a listing by taking a photo; title and price come after.
    \item \textbf{Verified seller badge via ID check} - Effort: 9, Value: High, Risk: Medium. Optional ID verification; needs a third-party vendor and a privacy review.
    \item \textbf{In-app pickup scheduling} - Effort: 7, Value: Medium, Risk: Medium. Buyer and seller agree on time and place inside the app.
    \item \textbf{Spam and fake-listing detection} - Effort: 6, Value: High, Risk: Medium. Adds basic automated checks; reduces moderation workload.
    \item \textbf{Featured listings (paid)} - Effort: 5, Value: Medium, Risk: Low. Sellers can pay a small fee to boost a listing; first monetisation step.
\end{enumerate}

\hrulefill

\subsubsection*{MentorMatch - Student-Mentor Platform}

\textbf{Product:} MentorMatch is a platform that connects university students with industry mentors for short career conversations. Students browse mentor profiles, request a 30-minute call, and rate the experience afterward. Its users are late-stage university students and volunteer mentors from various companies.

\textbf{Business context:}
\begin{itemize}
    \item The platform already supports profiles, search by field, booking 30-minute slots, and post-call ratings
    \item The team wants the next release to increase the number of completed first calls and reduce mentor drop-off
    \item Mentors are unpaid and frustrated by low-quality requests, so quality matters more than volume
    \item It is acceptable to make a request harder to send if it raises quality
\end{itemize}

\textbf{Goal:} Pick a set of improvements that raise the share of mentor requests that turn into actual completed calls.

\textbf{Release guidance:}
\begin{itemize}
    \item Prefer 3 to 4 selected improvements
    \item Suggested engineering budget: around 14 to 20 effort points
    \item Suggested timeline: around 5 to 6 weeks
    \item Team: 2 engineers, 1 designer, shared QA
    \item Prefer improvements that affect either request quality, scheduling, or reminders
    \item Avoid features that significantly increase mentor workload
\end{itemize}

\textbf{Candidate improvements:}
\begin{enumerate}
    \item \textbf{Structured request form} - Effort: 4, Value: High, Risk: Low. Students answer three short questions before sending a request; raises quality.
    \item \textbf{Smart mentor matching} - Effort: 10, Value: High, Risk: High. Suggests mentors based on the student's stated goal; needs ranking work and tuning.
    \item \textbf{Automatic calendar reminders} - Effort: 4, Value: High, Risk: Low. Email and calendar reminders; should reduce no-shows.
    \item \textbf{Mentor weekly availability cap} - Effort: 3, Value: Medium, Risk: Low. Lets mentors cap requests per week; reduces overload.
    \item \textbf{Premium fast-response tier (paid)} - Effort: 6, Value: Medium, Risk: Medium. Students pay a small fee for guaranteed faster mentor response; small revenue source.
\end{enumerate}

\hrulefill

\subsubsection*{TrekRoute - Hiking Route Planner}

\textbf{Product:} TrekRoute is a hiking route planner used by weekend hikers to plan day hikes and short multi-day trips. Hikers search trails, view elevation profiles, save routes for offline use, and check recent trail conditions. Its users are amateur and intermediate hikers in mountain regions.

\textbf{Business context:}
\begin{itemize}
    \item The product already supports trail search, elevation profiles, offline saving, and community trail reports
    \item The team wants the next release to improve safety on the trail and grow the share of users who plan multi-day trips
    \item TrekRoute relies on user-submitted trail reports, which are uneven in quality
    \item It is acceptable to include one safety feature even if it has medium risk
\end{itemize}

\textbf{Goal:} Pick a coherent set of improvements that make planning a trip easier and the actual hike safer.

\textbf{Release guidance:}
\begin{itemize}
    \item Prefer 3 to 4 selected improvements
    \item Suggested engineering budget: around 14 to 20 effort points
    \item Suggested timeline: around 5 to 6 weeks
    \item Team: 2 engineers, 1 designer, shared QA
    \item Prefer improvements that help either trip planning, on-trail safety, or report quality
    \item Avoid stacking multiple high-risk features
\end{itemize}

\textbf{Candidate improvements:}
\begin{enumerate}
    \item \textbf{Multi-day itinerary builder} - Effort: 7, Value: High, Risk: Medium. Lets hikers combine routes across days with overnight points.
    \item \textbf{Offline emergency info card} - Effort: 4, Value: High, Risk: Low. A printable and offline-ready card with route, contacts, and check-in time.
    \item \textbf{Trail report quality score} - Effort: 6, Value: Medium, Risk: Medium. Ranks reports by recency, photos, and reviewer history.
    \item \textbf{Weather forecast overlay} - Effort: 5, Value: High, Risk: Medium. Adds a weather layer to the route map; depends on a paid weather API.
    \item \textbf{Premium offline map packs} - Effort: 6, Value: Medium, Risk: Low. Paid high-detail map packs; first monetisation step beyond ads.
\end{enumerate}

\subsection*{Hard Scenarios}

\subsubsection*{AuroraPay - Cross-Border Payments}

\textbf{Product:} AuroraPay is a cross-border payments fintech that helps small businesses send and receive payments in multiple currencies. Customers create an account, verify their business, and send transfers that settle within hours instead of days. Its users are small import-export businesses and freelancers working with overseas clients.

\textbf{Business context:}
\begin{itemize}
    \item The product already supports onboarding, USD-EUR-GBP transfers, and simple invoicing
    \item AuroraPay operates in regulated markets and must satisfy strict KYC, AML, and sanctions screening rules
    \item The next release must keep the regulator and the partner banks comfortable, while improving customer experience
    \item A failed compliance review would freeze new account growth, so compliance items are effectively mandatory
    \item It is not acceptable to drop sanctions screening or transaction monitoring updates, even if they are expensive
\end{itemize}

\textbf{Goal:} Pick a coherent set of improvements that satisfy the upcoming compliance review and still deliver meaningful customer value.

\textbf{Release guidance:}
\begin{itemize}
    \item Prefer 3 to 4 selected improvements
    \item Suggested engineering budget: around 22 to 30 effort points
    \item Suggested timeline: around 8 to 10 weeks
    \item Team: 4 engineers, 1 designer, dedicated QA, compliance reviewer
    \item Mandatory: the sanctions screening update must ship in this release
    \item Avoid stacking two high-risk customer features alongside the mandatory compliance work
\end{itemize}

\textbf{Candidate improvements:}
\begin{enumerate}
    \item \textbf{Updated sanctions screening engine (mandatory)}. Effort: 10, Value: High, Risk: High. Required by the upcoming regulator review; replaces aging engine.
    \item \textbf{New currency corridor (AED)}. Effort: 9, Value: High, Risk: High. Opens a large customer segment; needs partner bank, KYC tuning, and FX work.
    \item \textbf{Real-time transaction status}. Effort: 6, Value: High, Risk: Medium. Shows transfer status changes in real time; reduces support load.
    \item \textbf{Bulk transfer upload}. Effort: 7, Value: Medium, Risk: Medium. Lets business customers upload a CSV of payees; improves enterprise fit.
    \item \textbf{Enhanced KYC re-verification flow}. Effort: 5, Value: Medium, Risk: Medium. Periodic re-verification; requested by compliance, lower customer value.
\end{enumerate}

\hrulefill

\subsubsection*{MediTrack - Hospital Medication Tracking}

\textbf{Product:} MediTrack is an inpatient medication tracking module added to an existing hospital electronic health record (EHR) system. Nurses use it to verify, administer, and document medication doses at the bedside; doctors review and adjust prescriptions. Its users are hospital nurses, doctors, and pharmacists at mid-sized regional hospitals.

\textbf{Business context:}
\begin{itemize}
    \item The module already supports prescription review, dose verification, and basic documentation
    \item The next release must satisfy a recurring hospital safety audit and the local healthcare regulator
    \item Any change must respect patient safety; a wrong dose or missing alert is a serious incident
    \item The hospital pilot has 200 nurses and is expanding to two more hospitals if this release lands well
    \item It is not acceptable to ship features that bypass dose verification or remove allergy checks
\end{itemize}

\textbf{Goal:} Pick a coherent set of improvements that pass the upcoming safety audit and improve clinician workflow without weakening safety controls.

\textbf{Release guidance:}
\begin{itemize}
    \item Prefer 3 to 4 selected improvements
    \item Suggested engineering budget: around 22 to 28 effort points
    \item Suggested timeline: around 8 to 10 weeks
    \item Team: 3 engineers, 1 clinical informatics specialist, dedicated QA, regulatory reviewer
    \item Mandatory: the high-alert medication double-check workflow must ship in this release
    \item Avoid stacking multiple risky workflow changes that would require re-training all nurses
\end{itemize}

\textbf{Candidate improvements:}
\begin{enumerate}
    \item \textbf{High-alert medication double-check workflow (mandatory)} - Effort: 9, Value: High, Risk: High. Required by the upcoming safety audit; two-nurse verification for high-risk drugs.
    \item \textbf{Barcode scanning at bedside} - Effort: 7, Value: High, Risk: Medium. Confirms patient and drug match before administration; reduces wrong-patient errors.
    \item \textbf{Allergy alert refinement} - Effort: 5, Value: Medium, Risk: Medium. Reduces alert fatigue by suppressing low-relevance warnings; needs clinical sign-off.
    \item \textbf{Offline mode during network outage} - Effort: 10, Value: High, Risk: High. Allows continued documentation if the hospital network drops; complex sync logic.
    \item \textbf{Customizable dashboard per ward} - Effort: 5, Value: Low, Risk: Low. Lets each ward arrange columns and filters; mostly cosmetic.
\end{enumerate}

\hrulefill

\subsubsection*{VoltGrid - EV Charging Network Operations}

\textbf{Product:} VoltGrid is an operations platform for an electric-vehicle charging network with 4,000 public charging stations across the country. Operations staff use it to monitor station health, dispatch field technicians, and coordinate with grid operators during peak demand. Its users are network operations engineers, field technicians, and partner energy providers.

\textbf{Business context:}
\begin{itemize}
    \item The platform already supports station health monitoring, ticketing, and basic load-shaping signals
    \item The next release must improve uptime and prepare for a national rollout that doubles the station count within a year
    \item Grid operators have started imposing demand-response obligations; missing those can cost the company contracts
    \item Field technicians are stretched and complain that the current ticketing flow wastes time
    \item It is acceptable to ship one ambitious feature if it clearly supports the rollout
\end{itemize}

\textbf{Goal:} Pick a coherent set of improvements that improve station uptime, prepare for scale, and respect grid-operator obligations.

\textbf{Release guidance:}
\begin{itemize}
    \item Prefer 3 to 4 selected improvements
    \item Suggested engineering budget: around 22 to 30 effort points
    \item Suggested timeline: around 8 to 10 weeks
    \item Team: 4 engineers, 1 SRE, 1 designer, dedicated QA
    \item Mandatory: demand-response signal handling must ship in this release
    \item Prefer improvements that reduce downtime, improve technician workflow, or support grid obligations
    \item Avoid stacking multiple risky infrastructure features in one release
\end{itemize}

\textbf{Candidate improvements:}
\begin{enumerate}
    \item \textbf{Demand-response signal handling (mandatory)}. Effort: 9, Value: High, Risk: High. Required by grid operators; throttles stations during peak load events.
    \item \textbf{Predictive station failure alerts} - Effort: 9, Value: High, Risk: Medium. Flags stations likely to fail within 48 hours; needs telemetry and a basic model.
    \item \textbf{Mobile ticketing app for field techs}. Effort: 7, Value: High, Risk: Medium. Replaces the desktop ticket flow; large workflow change for technicians.
    \item \textbf{Partner energy provider dashboard} - Effort: 6, Value: Medium, Risk: Low. Read-only view for grid partners; supports new contracts.
    \item \textbf{Multi-region failover for the control plane}. Effort: 10, Value: High, Risk: High. Reduces single-region outage risk before scaling to 8,000 stations.
\end{enumerate}

\clearpage

\section{Per-Scenario Results}
\label{app:results}

Tables~\ref{tab:none}, \ref{tab:protocol-only}, and \ref{tab:full-system} report the complete per-scenario negotiation metrics for the baseline, the protocol-only condition, and the full system, in the same order used for the macro-averaged summary in Table~\ref{tab:summary}. Each row corresponds to one of the eleven scenarios described in Table~\ref{tab:scenarios}; all three conditions use the same scenarios and the same three-agent setup of Product Manager, Software Engineer, and Business Representative. Table~\ref{tab:judge_quality} reports the blinded LLM-as-judge quality scores discussed in Section~\ref{sec:results}.

\begin{table*}[t]
\centering
\small
\begin{tabular}{llrrrr}
\hline
\textbf{Scenario (difficulty)} & \textbf{Turns} & \textbf{Total Tok} & \textbf{Cost (USD)} & \textbf{Carbon (gCO\textsubscript{2}e)} & \textbf{Time (s)} \\
\hline
Bookworm (simple)    & $27.3 \pm 8.5$  & $150{,}916 \pm 60{,}513$ & $0.0897 \pm 0.0378$ & $19.89 \pm 8.63$ & $402.1 \pm 170.4$ \\
DeskBird (simple)    & $21.9 \pm 13.0$ & $95{,}394 \pm 62{,}390$  & $0.0536 \pm 0.0347$ & $11.54 \pm 7.45$ & $254.7 \pm 163.0$ \\
PetReminder (simple) & $30.0 \pm 0.0$  & $164{,}066 \pm 31{,}151$ & $0.0971 \pm 0.0232$ & $21.50 \pm 5.69$ & $445.3 \pm 111.6$ \\
GreenSteps (simple)  & $30.0 \pm 0.0$  & $186{,}871 \pm 26{,}419$ & $0.1129 \pm 0.0187$ & $25.27 \pm 4.51$ & $520.9 \pm 73.8$  \\
FreshCart (medium)   & $25.1 \pm 9.2$  & $120{,}077 \pm 55{,}481$ & $0.0679 \pm 0.0323$ & $14.69 \pm 7.14$ & $306.8 \pm 142.9$ \\
Cobble (medium)      & $30.0 \pm 0.0$  & $158{,}457 \pm 25{,}665$ & $0.0913 \pm 0.0188$ & $19.93 \pm 4.60$ & $422.9 \pm 103.9$ \\
MentorMatch (medium) & $27.3 \pm 8.5$  & $169{,}770 \pm 63{,}187$ & $0.1014 \pm 0.0386$ & $22.55 \pm 8.71$ & $447.8 \pm 166.8$ \\
TrekRoute (medium)   & $30.0 \pm 0.0$  & $165{,}614 \pm 30{,}138$ & $0.0966 \pm 0.0218$ & $21.23 \pm 5.28$ & $439.6 \pm 110.0$ \\
AuroraPay (hard)     & $21.9 \pm 13.0$ & $108{,}617 \pm 73{,}153$ & $0.0628 \pm 0.0430$ & $13.75 \pm 9.50$ & $283.0 \pm 192.2$ \\
MediTrack (hard)     & $30.0 \pm 0.0$  & $210{,}820 \pm 36{,}417$ & $0.1312 \pm 0.0266$ & $29.79 \pm 6.47$ & $600.4 \pm 124.8$ \\
VoltGrid (hard)      & $30.0 \pm 0.0$  & $175{,}792 \pm 26{,}397$ & $0.1020 \pm 0.0195$ & $22.36 \pm 4.79$ & $442.5 \pm 95.7$  \\
\hline
\end{tabular}
\caption{Average negotiation metrics per scenario under the baseline system (no protocol, no agreement state; plain discussion, $n = 10$ runs each). Values are mean $\pm$ sample standard deviation.}
\label{tab:none}
\end{table*}

\begin{table*}[t]
\centering
\small
\begin{tabular}{llrrrr}
\hline
\textbf{Scenario (difficulty)} & \textbf{Turns} & \textbf{Total Tok} & \textbf{Cost (USD)} & \textbf{Carbon (gCO\textsubscript{2}e)} & \textbf{Time (s)} \\
\hline
Bookworm (simple)    & $30.8 \pm 0.4$  & $203{,}290 \pm 41{,}840$ & $0.1215 \pm 0.0311$ & $27.02 \pm 7.59$  & $507.7 \pm 137.0$ \\
DeskBird (simple)    & $27.0 \pm 8.4$  & $158{,}511 \pm 63{,}337$ & $0.0935 \pm 0.0374$ & $20.66 \pm 8.28$  & $401.7 \pm 159.5$ \\
PetReminder (simple) & $30.8 \pm 0.4$  & $188{,}501 \pm 31{,}750$ & $0.1112 \pm 0.0237$ & $24.58 \pm 5.84$  & $483.8 \pm 109.4$ \\
GreenSteps (simple)  & $30.7 \pm 0.5$  & $208{,}393 \pm 31{,}414$ & $0.1227 \pm 0.0191$ & $27.09 \pm 4.33$  & $554.1 \pm 107.4$ \\
FreshCart (medium)   & $27.8 \pm 8.7$  & $164{,}008 \pm 64{,}106$ & $0.0969 \pm 0.0396$ & $21.44 \pm 8.98$  & $426.7 \pm 172.0$ \\
Cobble (medium)      & $27.9 \pm 8.8$  & $169{,}950 \pm 62{,}482$ & $0.0995 \pm 0.0373$ & $21.91 \pm 8.31$  & $436.1 \pm 164.9$ \\
MentorMatch (medium) & $26.5 \pm 9.1$  & $153{,}478 \pm 68{,}323$ & $0.0888 \pm 0.0400$ & $19.44 \pm 8.82$  & $378.1 \pm 166.1$ \\
TrekRoute (medium)   & $28.6 \pm 6.9$  & $193{,}848 \pm 65{,}393$ & $0.1164 \pm 0.0412$ & $25.97 \pm 9.45$  & $510.1 \pm 179.4$ \\
AuroraPay (hard)     & $18.0 \pm 13.5$ & $108{,}037 \pm 98{,}011$ & $0.0638 \pm 0.0580$ & $14.09 \pm 12.85$ & $285.8 \pm 254.9$ \\
MediTrack (hard)     & $30.0 \pm 2.8$  & $224{,}001 \pm 49{,}780$ & $0.1361 \pm 0.0319$ & $30.52 \pm 7.35$  & $597.4 \pm 139.0$ \\
VoltGrid (hard)      & $31.0 \pm 0.0$  & $223{,}783 \pm 49{,}315$ & $0.1352 \pm 0.0366$ & $30.25 \pm 8.94$  & $587.7 \pm 151.0$ \\
\hline
\end{tabular}
\caption{Average negotiation metrics per scenario under the protocol-only system (protocol without agreement state, $n = 10$ runs each). Values are mean $\pm$ sample standard deviation.}
\label{tab:protocol-only}
\end{table*}

\begin{table*}[t]
\centering
\small
\begin{tabular}{llrrrr}
\hline
\textbf{Scenario (difficulty)} & \textbf{Turns} & \textbf{Total Tok} & \textbf{Cost (USD)} & \textbf{Carbon (gCO\textsubscript{2}e)} & \textbf{Time (s)} \\
\hline
Bookworm (simple)    & $7.7 \pm 2.2$  & $25{,}872 \pm 12{,}523$ & $0.0154 \pm 0.0070$ & $3.42 \pm 1.52$ & $90.0 \pm 53.8$  \\
DeskBird (simple)    & $10.4 \pm 3.9$ & $41{,}517 \pm 23{,}239$ & $0.0247 \pm 0.0135$ & $5.47 \pm 2.95$ & $126.1 \pm 65.4$ \\
PetReminder (simple) & $9.7 \pm 3.4$  & $39{,}963 \pm 24{,}269$ & $0.0245 \pm 0.0149$ & $5.53 \pm 3.35$ & $125.7 \pm 71.6$ \\
GreenSteps (simple)  & $9.8 \pm 3.5$  & $38{,}902 \pm 21{,}481$ & $0.0232 \pm 0.0123$ & $5.17 \pm 2.67$ & $133.7 \pm 55.8$ \\
FreshCart (medium)   & $8.8 \pm 2.7$  & $32{,}050 \pm 15{,}345$ & $0.0196 \pm 0.0091$ & $4.41 \pm 2.04$ & $99.6 \pm 43.2$  \\
Cobble (medium)      & $8.9 \pm 3.1$  & $34{,}934 \pm 18{,}254$ & $0.0203 \pm 0.0108$ & $4.46 \pm 2.42$ & $104.9 \pm 57.3$ \\
MentorMatch (medium) & $9.8 \pm 4.9$  & $39{,}879 \pm 25{,}611$ & $0.0228 \pm 0.0137$ & $4.94 \pm 2.88$ & $110.7 \pm 62.9$ \\
TrekRoute (medium)   & $10.9 \pm 4.2$ & $50{,}177 \pm 32{,}122$ & $0.0298 \pm 0.0190$ & $6.62 \pm 4.19$ & $146.4 \pm 87.8$ \\
AuroraPay (hard)     & $7.5 \pm 3.8$  & $27{,}887 \pm 19{,}759$ & $0.0168 \pm 0.0113$ & $3.74 \pm 2.48$ & $81.9 \pm 54.6$  \\
MediTrack (hard)     & $7.3 \pm 6.0$  & $30{,}888 \pm 38{,}851$ & $0.0190 \pm 0.0221$ & $4.29 \pm 4.79$ & $151.9 \pm 229.8$ \\
VoltGrid (hard)      & $8.0 \pm 3.4$  & $32{,}797 \pm 20{,}967$ & $0.0205 \pm 0.0122$ & $4.66 \pm 2.67$ & $105.2 \pm 62.6$ \\
\hline
\end{tabular}
\caption{Average negotiation metrics per scenario under the full system (protocol + agreement state, $n = 10$ runs each). Values are mean $\pm$ sample standard deviation.}
\label{tab:full-system}
\end{table*}

\begin{table}[t]
\centering
\small
\setlength{\tabcolsep}{4pt}
\begin{tabular}{lccc}
\toprule
\textbf{Criterion} & \textbf{Base.} & \textbf{Proto.} & \textbf{Full} \\
\midrule
Within budget                & 1.00 & 1.00 & 1.00 \\
Within timeline              & 1.00 & 1.00 & 1.00 \\
Technically feasible         & 1.00 & 0.82 & 1.00 \\
Mandatory features included  & 1.00 & 1.00 & 1.00 \\
No contradictions            & 0.91 & 0.82 & 1.00 \\
Clear justification          & 1.00 & 1.00 & 1.00 \\
Stakeholder trade-offs       & \textbf{0.00} & \textbf{0.36} & \textbf{0.91} \\
\midrule
\textbf{Mean total (of 7)}   & \textbf{5.91} & \textbf{6.00} & \textbf{6.91} \\
\bottomrule
\end{tabular}
\caption{LLM-as-judge quality scores by criterion and condition ($n = 11$ sampled runs per condition, one per scenario). Binary criteria show the proportion of runs satisfying each criterion; the final row shows the mean total score out of 7. The judge model did not know which condition produced each answer.}
\label{tab:judge_quality}
\end{table}

\end{document}